\documentclass{SciPost}

\hypersetup{
  colorlinks,
  linkcolor={red!50!black},
  citecolor={blue!50!black},
  urlcolor={blue!80!black}
}

\usepackage[bitstream-charter]{mathdesign}
\DeclareSymbolFont{usualmathcal}{OMS}{cmsy}{m}{n}
\DeclareSymbolFontAlphabet{\mathcal}{usualmathcal}

\fancypagestyle{SPstyle}{
  \fancyhf{}
  \lhead{\colorbox{scipostblue}{\bf \color{white} ~SciPost Physics Codebases }}
  \rhead{{\bf \color{scipostdeepblue} ~Submission }}
  
  \fancyfoot[C]{\textbf{\thepage}}
}

\usepackage{booktabs}
\usepackage{placeins}
\usepackage{etoolbox}
\usepackage{listings}
\usepackage{tikz}
\usetikzlibrary{arrows.meta}

\definecolor{qqblue}{HTML}{397378}
\definecolor{qqorange}{HTML}{FF986E}
\definecolor{qqgray}{HTML}{506166}

\lstdefinestyle{python}{
  language=Python,
  basicstyle=\ttfamily\scriptsize,
  keywordstyle=\bfseries\color{qqblue},
  commentstyle=\itshape\color{qqgray},
  stringstyle=\color{red!45!black},
  showstringspaces=false,
  columns=fullflexible,
  keepspaces=true,
  breaklines=true,
  frame=single,
  rulecolor=\color{black!25},
  backgroundcolor=\color{black!4},
  numbers=left,
  numberstyle=\tiny\color{qqgray},
  numbersep=6pt,
  firstnumber=auto,
  xleftmargin=6mm,
  framexleftmargin=5mm,
  xrightmargin=1mm,
  aboveskip=8pt,
  belowskip=8pt
}
\lstdefinestyle{noexec}{style=python, numbers=none}
\AtBeginEnvironment{lstlisting}{\par\nolinenumbers}
\makeatletter
\lst@AddToHook{Init}{\nobreak}
\lst@AddToHook{EveryPar}{\vadjust{\nobreak}}
\makeatother

\newcommand{\code}[1]{\texttt{#1}}

\begin{document}

\pagestyle{SPstyle}

\begin{center}{\Large \textbf{\color{scipostdeepblue}{
        QoolQit: a Python library for algorithm development\\
        in the Rydberg analog model\\
  }}}
\end{center}

\begin{center}\textbf{
Alessandro Santini\textsuperscript{1$\star$},
    Stefano Grava\textsuperscript{1}, Francesco Ferrulli\textsuperscript{1}, Vittorio Vitale\textsuperscript{1}
    }
\end{center}

\begin{center}
  {\bf 1} Pasqal, 24 rue Emile Baudot, 91120 Palaiseau, France
  \\[\baselineskip]
  
  $\star$ \href{mailto:alessandro.santini@pasqal.com}{\small alessandro.santini@pasqal.com}
\end{center}

\section*{\color{scipostdeepblue}{Abstract}}
\textbf{\boldmath{%
    Arrays of neutral atoms excited to Rydberg states can realize programmable quantum
    spin models and can be operated as both digital and analog quantum processors. We
    present QoolQit, an open-source Python library for writing, compiling and executing
    analog quantum algorithms on such processors.
    A QoolQit program consists of a register containing the atomic positions and a global time-dependent drive with an optional local detuning, both expressed in dimensionless units.
    A compilation step then maps the program to
    physical units for a given target device, so that the same program can run on
    different backends, including emulators and quantum processing units. The library is
    aimed at algorithm and software developers working at the level of the Hamiltonian.
    We illustrate it with a complete example and two applications to many-body physics, run on neutral-atom quantum processors.
}}

\vspace{\baselineskip}

\noindent\textcolor{white!90!black}{%
  \fbox{\parbox{0.975\linewidth}{%
      \textcolor{white!40!black}{
        \begin{tabular}{lr}%
          \begin{minipage}{0.6\textwidth}%
            {\small Copyright attribution to authors. \newline
              This work is a submission to SciPost Physics Codebases. \newline
              License information to appear upon publication. \newline
            Publication information to appear upon publication.}
          \end{minipage} &
          \begin{minipage}{0.4\textwidth}
            {\small Received Date \newline Accepted Date \newline Published Date}%
          \end{minipage}
      \end{tabular}}
  }}
}


\vspace{10pt}
\noindent\rule{\textwidth}{1pt}
\tableofcontents
\noindent\rule{\textwidth}{1pt}
\vspace{10pt}

\section{Introduction}
\label{sec:intro}

Neutral atoms trapped in arrays of optical tweezers can be arranged individually in
user-defined geometries~\cite{Barredo2016,Endres2016}. When excited to Rydberg states,
the atoms interact strongly over distances of several
micrometers~\cite{Saffman2010,Browaeys2020}. Driven by a global laser, they realize a model of interacting two-level systems whose couplings are set by the atomic positions. In this mode of
operation, referred to as analog, the processor implements the continuous dynamics
generated by the corresponding spin Hamiltonian. Experiments in this regime have studied
Ising-type models with tens to hundreds of
atoms~\cite{Labuhn2016,Bernien2017,Scholl2021,Ebadi2021,leclerc2026onetoone}. Beyond quantum simulation, the
same Hamiltonian is used to address optimization problems, such as maximum independent set and quadratic unconstrained binary optimization~\cite{Pichler2018,Ebadi2022,Nguyen2023,Dalyac2024,cazals2026identifying,cazals2025quantum} and machine learning on
graph-structured data~\cite{Henry2021,Albrecht2023} and on other data, for instance with quantum reservoir computing~\cite{Kornjaca2024,Gyurik2025}.

Writing a program for such a processor amounts to choosing the atomic positions and the
time dependence of the amplitude and detuning of the
drive~\cite{Henriet2020,Morgado2021}. In physical units, the admissible values depend on
the device: the atomic species and the Rydberg level fix the interaction coefficient,
while the hardware fixes the minimum interatomic distance, the maximum Rabi frequency and
the maximum run duration. As a result, a program written in micrometers, radians per
microsecond and nanoseconds for one device generally has to be rewritten for another. The
physics of the program, however, depends only on dimensionless ratios: the drive strength
relative to the interactions, and the duration relative to the interaction time scale.

For instance, the blockade of two neighboring atoms requires a Rabi frequency $\Omega$
much smaller than their interaction $J$~\cite{Jaksch2000,Lukin2001,Urban2009,Gaetan2009}. The Rabi frequencies (in rad/$\mu$s) and the
distances (in $\mu$m) that satisfy this condition change with the Rydberg level and
the minimum spacing of the device, whereas the condition $\Omega \ll J$ is the same on
every device.

QoolQit~\cite{qoolqit} is a Python library that brings to the programming of neutral-atom processors the standard practice of many-body physics, working in units of one coupling.
Programs for the global analog mode are written in dimensionless units of an interaction energy, by default the largest one that a device can produce.
A \textit{compilation step} converts the program to the physical units of a chosen device, checks that the device constraints are satisfied, and produces the corresponding pulse-level instructions handled by Pulser~\cite{Silverio2022}. Programs
are therefore portable: the same program can be compiled for several devices and executed on emulators or quantum processing units (QPUs) without modification.

The library is aimed at algorithm and software developers who work at the level of the Hamiltonian and leave hardware-specific details to the compiler. This includes developers of hybrid quantum-classical applications, who can focus on the quantum part of the workflow. The library also includes graph utilities and embedding algorithms that map a problem defined by a graph
or a matrix onto a register. Numerical emulation relies on
QuTiP~\cite{Johansson2012,Johansson2013,Lambert2026} or a state-vector emulator for small systems, and on a matrix-product-state emulator for larger ones~\cite{Bidzhiev2025}.

In this paper we go in detail through the workflow of QoolQit. Section~\ref{sec:code} presents the dimensionless
model (Section~\ref{sec:model}), the role of QoolQit in the software stack (Section~\ref{sec:pasqal-stack}), together with the installation and structure of the
library (Section~\ref{sec:architecture}). Section~\ref{sec:walkthrough} is a guided
walkthrough based on the Rydberg blockade of two atoms, from program definition to
execution, and ends with the tools for local detuning and problem embedding
(Section~\ref{sec:dmm-embedding}). Section~\ref{sec:applications} presents two
applications, and Section~\ref{sec:conclusion} contains our conclusions.

\section{Model and structure of the library}
\label{sec:code}

\subsection{The Rydberg analog model}
\label{sec:model}
Each atom encodes a qubit in two electronic states, the ground state $|g\rangle \equiv
|0\rangle$ and a Rydberg state $|r\rangle \equiv |1\rangle$. A QoolQit program specifies
the time-dependent Hamiltonian
\begin{equation}
  \label{eq:hamiltonian}
  H(t) =
  \sum_{i<j} J_{ij}\, \hat{n}_i \hat{n}_j
  + \frac{\Omega(t)}{2} \sum_i \left( \cos\phi\; \hat{\sigma}^x_i +
  \sin\phi\; \hat{\sigma}^y_i \right)
  - \sum_i \left[ \delta(t) + \epsilon_i\, \Delta(t)
  \right] \hat{n}_i ,
\end{equation}
which generates the evolution of a register of $N$ atoms from the initial state
$|0\rangle^{\otimes N}$. All quantities in the Hamiltonian are dimensionless, and
throughout the paper the symbols $r$, $J$, $\Omega$, $\delta$, $\Delta$ and $t$ denote
dimensionless quantities. Here $\hat{\sigma}^{x,y,z}_i$ are the Pauli operators of atom $i$
in the basis $\{|g\rangle, |r\rangle\}$, so that
\begin{equation}
  \label{eq:pauli}
  \hat{\sigma}^z =   |g\rangle\langle g|- |r\rangle\langle r| , \qquad
  \hat{n} = \frac{1 - \hat{\sigma}^z}{2} = |r\rangle\langle r| ,
\end{equation}
and $\hat{n}_i$ is the Rydberg occupation of atom $i$. With this convention, the drive
term of one atom is $(\Omega/2) \left( e^{i\phi}|r\rangle\langle g| + e^{-i\phi}
|g\rangle\langle r| \right)$.
The first term of Eq.~\eqref{eq:hamiltonian} is the interaction between atoms that are
both in the Rydberg state, with $J_{ij} = r_{ij}^{\,-6}$ depending on
their distance $r_{ij}$~\cite{Saffman2010,Browaeys2020}.
The second term is the drive, a laser field that couples $|g\rangle$ to $|r\rangle$ on
all atoms with amplitude $\Omega$ and phase $\phi$. The phase sets the axis in
the $x$--$y$ plane of the Bloch sphere around which the drive rotates each atom.
The third term is the detuning from the transition, with a global part $\delta$
and an optional local part $\epsilon_i \Delta$. The local part has a time
dependence $\Delta(t) \le 0$ common to all atoms and a spatial pattern
fixed by the weights $\epsilon_i \in [0,1]$, so it can only lower the detuning.

At the end of the evolution, all atoms are measured in the computational basis, and each
run returns a bitstring $x = x_0 x_1 \dots x_{N-1}$, with $x_i \in \{0,1\}$,
corresponding to the basis state $|x_0 x_1 \dots x_{N-1}\rangle$.

\paragraph{Ising form.}
With $\hat{n}_i = (1 - \hat{\sigma}^z_i)/2$ and $\phi = 0$, Eq.~\eqref{eq:hamiltonian}
takes the form of an Ising model in a transverse and a longitudinal field,
\begin{equation}
  \label{eq:ising}
  H =
  \sum_{i<j} \frac{J_{ij}}{4}\, \hat{\sigma}^z_i \hat{\sigma}^z_j
  + \frac{\Omega}{2} \sum_i \hat{\sigma}^x_i
  + \frac{1}{2} \sum_i \Big[ \delta_i - \frac{1}{2} \sum_{j \neq i}
  J_{ij} \Big] \hat{\sigma}^z_i + \mathrm{const} ,
\end{equation}
where $\delta_i = \delta + \epsilon_i \Delta$ is the total
detuning of atom $i$.
The interaction is antiferromagnetic, the drive amplitude acts as a transverse field, and
the detuning acts as a longitudinal field. The interactions reduce this longitudinal
field by a site-dependent amount $\frac{1}{2}\sum_{j \neq i} J_{ij}$, so that
atoms at the edge of the register, which have fewer neighbors, feel a larger field than
atoms in the bulk, even when the detuning is uniform.

\paragraph{Relation to physical units.}
A physical value is the product of a dimensionless quantity and a unit. Three units enter the model, for distance ($r_0$, in $\mu$m), energy ($E_0$, in rad/$\mu$s) and time ($t_0$, in $\mu$s). Two atoms at the distance $r_{ij}$ of the program are
placed at the physical distance $r_0\, r_{ij}$, the drive has the physical amplitude
$E_0\, \Omega$ and the physical detunings $E_0\, \delta$ and $E_0\, \Delta$, and the time
$t$ corresponds to the physical time $t_0\, t$. With $\hbar = 1$, the atoms then evolve
under the Hamiltonian
\begin{equation}
  \label{eq:physical-hamiltonian}
  \sum_{i<j} \frac{C_6}{(r_0\, r_{ij})^{6}}\, \hat{n}_i \hat{n}_j
  + \frac{E_0\, \Omega(t)}{2} \sum_i \left( \cos\phi\; \hat{\sigma}^x_i + \sin\phi\;
  \hat{\sigma}^y_i \right)
  - E_0 \sum_i \left[ \delta(t) + \epsilon_i\, \Delta(t) \right] \hat{n}_i ,
\end{equation}
where $C_6$ is the van der Waals coefficient of the Rydberg level in use. This
Hamiltonian is equal to $E_0\, H(t)$, with $H$ given by Eq.~\eqref{eq:hamiltonian}, and the Schr\"odinger equation keeps its form, $i\,
\partial_{t} |\psi\rangle = H |\psi\rangle$, provided that
\begin{equation}
  \label{eq:invariants}
  E_0\, r_0^{6} = C_6, \qquad E_0\, t_0 = 1 .
\end{equation}
The three units are therefore fixed by the choice of one of them.

Every device has a minimum distance $r_{\min}$ at which two atoms can be placed, and
therefore a maximum interaction strength
\begin{equation}
  \label{eq:jmax}
  J_{\max} = \frac{C_6}{r_{\min}^{6}} .
\end{equation}
By default, QoolQit sets $r_0 = r_{\min}$, which gives $E_0 = J_{\max}$: the unit of
energy is the interaction between two atoms at the minimum distance. With this choice,
every register that the device can realize satisfies $r_{ij} \geq 1$, hence
$J_{ij} \leq 1$. The constants $C_6$ and $r_{\min}$ are properties of the device
and enter only at compilation. Together with $J_{\max}$ and the three units, they are the
only symbols of this paper that carry physical dimensions.

\paragraph{Rescaling.}
The evolution generated by Eq.~\eqref{eq:hamiltonian} is unchanged by the transformation
\begin{equation}
  \label{eq:rescaling}
  H \to \alpha H, \qquad t \to t/\alpha ,
\end{equation}
with $\alpha > 0$, which multiplies all energies by $\alpha$, divides all distances by
$\alpha^{1/6}$ and divides the duration by $\alpha$. A program therefore defines a family
of equivalent physical implementations. By default, the compiler translates the program
as written, with the conversion factors of the device.
Optionally, it uses this freedom to select the implementation with the \textit{largest
energy scale} allowed by the device, and hence the \textit{shortest duration}
(Section~\ref{sec:compilation}).

\paragraph{Regimes.}
In dimensionless units, the physical regime of a program can be read directly from its
parameters. The behavior of a pair of atoms $(i,j)$ is set by the ratios
$\Omega/J_{ij}$ and $t\,J_{ij}$. For a pair at unit
distance, $J_{ij} = 1$ and the two ratios reduce to
$\Omega$ and $t$ themselves.

The first ratio compares the drive with the interaction of the pair:
\begin{enumerate}
    \item $\Omega/J_{ij} \ll 1$: the interaction shifts the doubly excited state
    $|rr\rangle$ out of resonance with the drive, so that the two atoms cannot
    be excited at the same time. This is the Rydberg
    blockade~\cite{Jaksch2000,Lukin2001,Urban2009,Gaetan2009}. It applies to
    pairs closer than the blockade radius $r_b = \Omega^{-1/6}$, at which
    $J = \Omega$;
  \item $\Omega/J_{ij} \sim 1$: the drive and the interaction compete;
  \item $\Omega/J_{ij} \gg 1$: the drive dominates and the interaction acts
    as a perturbation.
\end{enumerate}

In a register with several distances, different pairs are in different regimes at the same time. The second ratio compares the duration with the interaction time of the pair: for $t\,J_{ij} \ll 1$ the interaction has no time to correlate the two atoms, while for $t\,J_{ij} \gtrsim 1$ they become correlated.
The closest pairs are correlated first; distant atoms are correlated later, mostly through chains of close neighbors rather than through their weak direct interaction, so that correlations spread at a finite velocity (Section~\ref{sec:quench}).

\subsection{QoolQit in the software stack}
\label{sec:pasqal-stack}

\begin{figure}[htb]
  \centering
\begin{tikzpicture}[
    x=1cm, y=1cm,
    box/.style={draw=qqgray, fill=white, rounded corners=1.5pt, minimum height=6mm,
      inner xsep=3pt, inner ysep=1.5pt, font=\footnotesize, align=center},
    qq/.style={box, fill=qqblue!20, draw=qqblue, font=\footnotesize\bfseries},
    panel/.style={fill=qqblue!7, draw=qqblue!25, rounded corners=3pt},
    hdr/.style={font=\small, align=left, anchor=north west, inner sep=0pt},
    users/.style={font=\footnotesize\itshape, text=qqgray, align=right, anchor=east},
    sub/.style={font=\scriptsize, text=qqgray, align=center, inner sep=1.5pt},
    lab/.style={font=\scriptsize\ttfamily, text=qqgray, inner sep=1.5pt},
    arr/.style={-{Stealth[length=1.8mm]}, draw=qqgray, line width=0.5pt},
    group/.style={draw=qqgray!70, rounded corners=2pt},
  ]
  \def\desc#1{{\scriptsize\mdseries\color{qqgray}#1}}

  \draw[panel] (0.02,  0.00) rectangle (14.98, -1.10);
  \draw[panel] (0.02, -1.25) rectangle (14.98, -2.50);
  \draw[panel] (0.02, -2.65) rectangle (14.98, -4.36);
  \draw[panel] (0.02, -4.51) rectangle (14.98, -6.77);

  \node[hdr] at (0.2, -0.15) {Real-world\\solutions};
  \node[hdr] at (0.2, -1.40) {Quantum\\applications};
  \node[hdr] at (0.2, -2.80) {Quantum\\SDKs};
  \node[hdr] at (0.2, -4.66) {Execution};

  \node[users] at (14.8, -0.55) {Domain experts};
  \node[users] at (14.8, -1.98) {Mathematical\\modelers};
  \node[users] at (14.8, -3.15) {Quantum-active\\researchers};
  \node[users] at (14.8, -3.90) {Quantum experts};
  \node[users] at (14.8, -5.64) {Execution and\\infrastructure\\experts};

  \node[box, minimum width=86mm] (usecases) at (7.3, -0.55)
    {Use cases: logistics, finance, energy, telecom,\\chemistry, materials science};

  \foreach \x/\w/\name/\label in {4.275/25.5/optim/Optimization, 7.300/30/sim/Quantum simulation,
      10.325/25.5/ml/Machine learning} {
    \node[box, minimum width=\w mm] (\name) at (\x, -2.00) {\strut\label};
  }
  \draw[arr] (usecases.south) -- (sim.north);
  \foreach \name in {optim, ml} \draw[arr] (sim.north |- 0, -1.40) -| (\name.north);

  \node[qq, minimum width=34mm] (qoolqit) at (4.7, -3.65)
    {QoolQit\\\desc{dimensionless units,}\\\desc{hardware abstraction}};
  \node[box, minimum width=30mm] (pulser) at (10.1, -3.65)
    {Pulser\\\desc{physical units,}\\\desc{hardware access}};
  \draw[arr] (qoolqit.north |- optim.south) -- (qoolqit.north);
  \draw[arr, -] (sim.south) |- (qoolqit.north |- 0, -2.80) (ml.south) |- (sim.south |- 0, -2.80);
  \node[sub, fill=qqblue!7, inner ysep=0pt] at (6.0, -2.80) {embedding};
  \draw[arr] (qoolqit.east) -- node[lab, above] {compile\_to()} (pulser.west);

  \node[box, minimum width=86mm] (middleware) at (7.3, -5.06)
    {Pasqal Cloud, third-party providers: job dispatch};
  \draw[arr] (pulser.south) -- (pulser.south |- middleware.north);
  \draw[group] (3.0, -5.70) rectangle (9.3, -6.62);
  \node[font=\footnotesize, fill=qqblue!7, inner xsep=2pt, inner ysep=0pt, anchor=west]
    at (3.25, -5.70) {Emulators};
  \foreach \x/\w/\label in {4.45/25/pulser-simulation, 6.65/15/emu-sv, 8.35/15/emu-mps} {
    \node[box, minimum width=\w mm] at (\x, -6.17) {\strut\label};
  }
  \node[box, minimum width=20mm, minimum height=9.2mm] (qpus) at (10.6, -6.16) {QPUs};
  \draw[arr] (6.15, 0 |- middleware.south) -- (6.15, -5.70);
  \draw[arr] (10.6, 0 |- middleware.south) -- (qpus.north);
\end{tikzpicture}%
  \caption{Software stack of Pasqal.
    The light-teal panels are the four layers, with QoolQit highlighted, and the expected users of each layer are listed on the right.
    Arrows follow a problem from the use case to its execution, on an emulator or a QPU.
    Their labels mark the embedding of the problems of the application libraries, defined on graphs or matrices, in a QoolQit register (Section~\ref{sec:dmm-embedding}) and the compilation (Section~\ref{sec:compilation}).}
  \label{fig:pasqal-stack}
\end{figure}
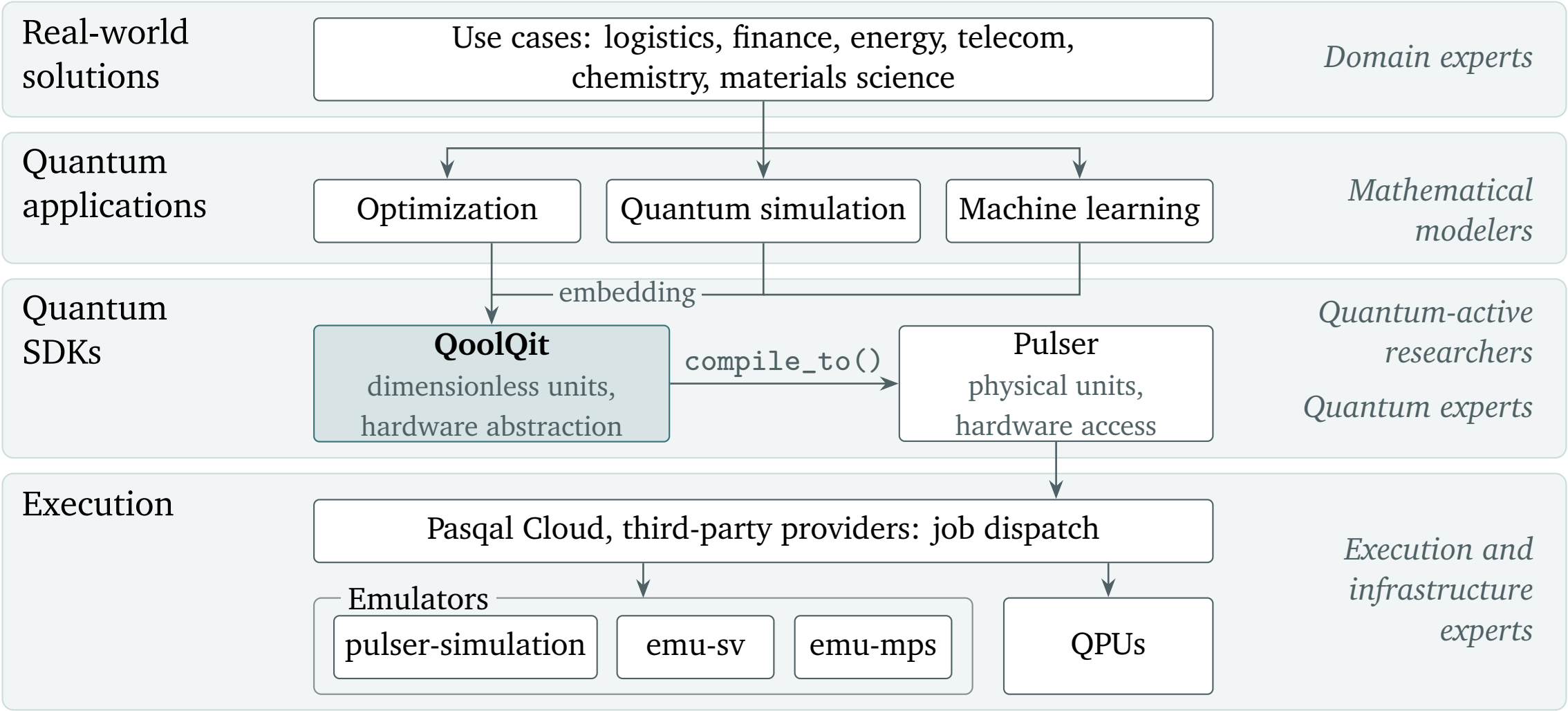

The software that Pasqal provides for its processors is organized in four layers, which follow the steps from a problem to its solution on a quantum processor.
Figure~\ref{fig:pasqal-stack} shows a simplified view of them from the perspective of QoolQit, and the Pasqal documentation gives a comprehensive overview at \url{https://docs.pasqal.com/}.
Each layer is addressed to users with a different knowledge of quantum computing.

The first layer, real-world solutions, contains the use cases, in domains such as logistics, finance, energy, telecommunications, chemistry and materials science.
Its users are domain experts, interested in the impact of a solution rather than in the method that produces it, and need no knowledge of quantum computing.

The second layer, quantum applications, solves the technical problems derived from the use cases, such as combinatorial optimization, the quantum simulation of materials and machine learning, with hybrid quantum-classical algorithms.
Its users are mathematical modelers, who employ its libraries, such as qubo-solver~\cite{QuboSolver} for optimization, without a detailed knowledge of the quantum part.
The Pasqal documentation lists the open-source application libraries currently available.

The third layer contains the quantum software development kits (SDKs), libraries to design and run quantum algorithms on neutral-atom hardware, on which the applications of the second layer are built.
Its users belong to two groups: \textit{quantum-active researchers}, for instance in optimization, machine learning or materials science, who have a partial knowledge of quantum computing and look for quantum algorithms that improve the solution of their problems, and \textit{quantum experts}, with a background in quantum computing or quantum physics, who develop new quantum algorithms and software components.
The quantum-active researchers thus lie at the interface between the modelers of the second layer and the quantum experts.
QoolQit is designed for both groups.
A QoolQit program is written in the dimensionless units of Section~\ref{sec:model}, close to the formulation of the problem, and abstracts the hardware away: the compiler sets its physical values for the chosen device and converts it to a Pulser sequence (Section~\ref{sec:compilation}).
Pulser~\cite{Silverio2022} has a lower level of abstraction and gives direct access to the hardware: a Pulser program is a register of atomic positions and a sequence of pulses acting on them, written in physical units for a given device, and it is the representation that is sent to the emulators and to the QPUs.
This level gives full control of the hardware and suits the quantum experts, but a program has to be adapted to match the hardware constraints of each device.
Other SDKs for analog neutral-atom processors work at the same level, among which Bloqade~\cite{Bloqade}, developed by QuEra, and the analog Hamiltonian simulation (AHS) module of Amazon Braket~\cite{BraketAHS,Wurtz2023}.

The last layer, execution, is about the integration, benchmarking and scaling of the algorithms.
QoolQit programs can be run by submitting jobs through Pasqal Cloud~\cite{PasqalCloud} or third-party cloud providers~\cite{PasqalProviders}, which dispatch them to the QPUs or to the emulators of Section~\ref{sec:backends}: pulser-simulation~\cite{Silverio2022}, emu-sv and emu-mps~\cite{Bidzhiev2025}.
Every program runs on this layer, but its direct users are execution and infrastructure experts, such as software engineers and high-performance computing specialists, who work on hybrid workflows, emulation resources and cloud access.

\subsection{Installation and architecture}
\label{sec:architecture}

QoolQit is distributed on the Python Package Index
\begin{lstlisting}[style=noexec, language=bash]
pip install qoolqit
pip install "qoolqit[extras]"
\end{lstlisting}
The second command also installs the optional dependencies, among which the state-vector
and matrix-product-state emulators~\cite{Bidzhiev2025}.
The source code is hosted at \url{https://github.com/pasqal-io/qoolqit} under the Pasqal Open-Source Software License (MIT-derived), and version 1.8.0, described in this paper, is archived on Zenodo~\cite{qoolqit}.
The documentation is available at \url{https://docs.pasqal.com/qoolqit/}.

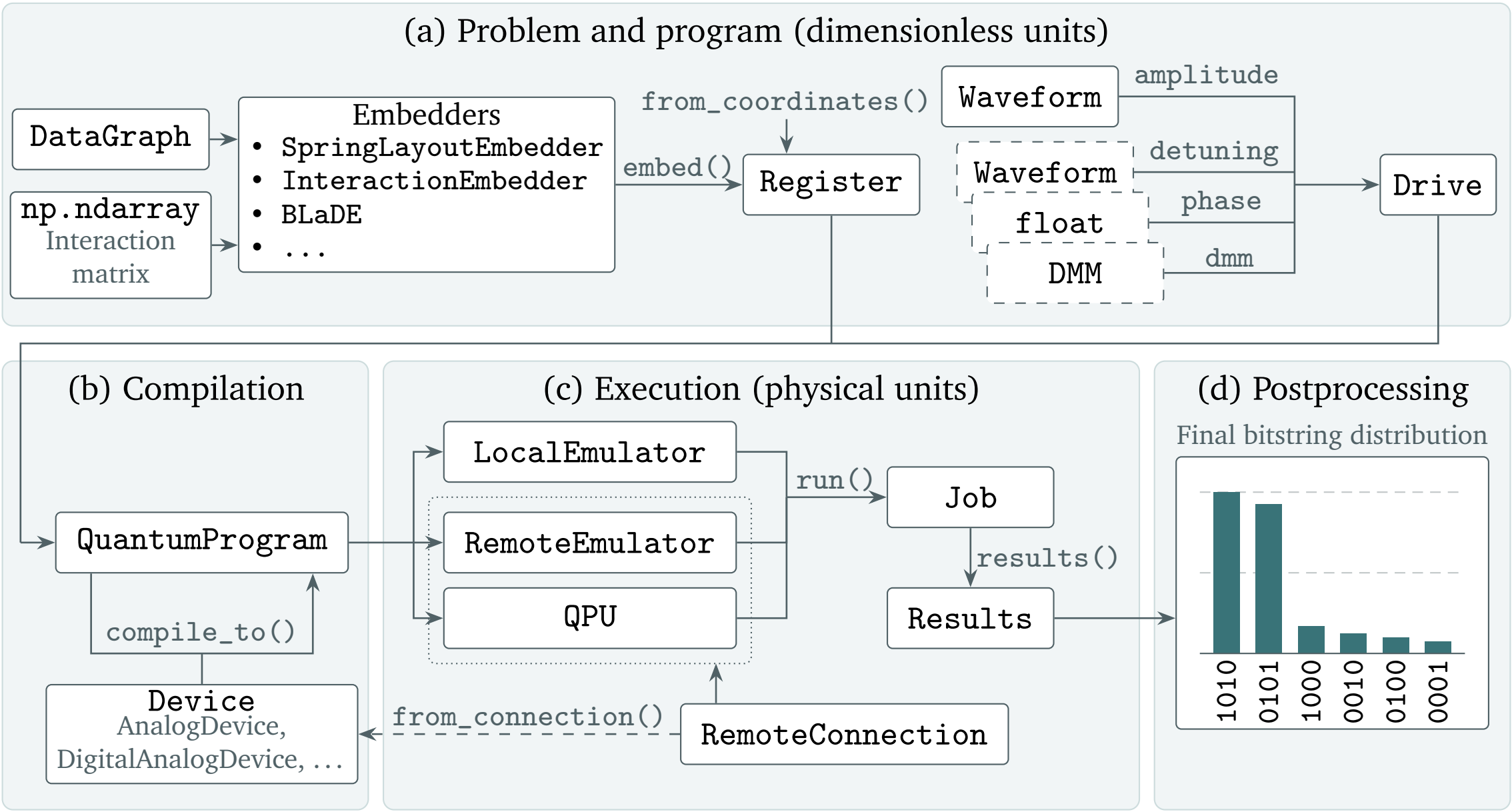
\begin{figure}[htb]
  \centering
  \begin{tikzpicture}[
    box/.style={draw=qqgray, fill=white, rounded corners=1.5pt, minimum height=6mm,
      inner xsep=3pt, inner ysep=1.5pt, font=\footnotesize\ttfamily, align=center},
    opt/.style={box, dashed},
    panel/.style={fill=qqblue!7, draw=qqblue!25, rounded corners=3pt},
    hdr/.style={font=\small},
    sub/.style={font=\scriptsize, text=qqgray, align=center, inner sep=1.5pt},
    lab/.style={font=\scriptsize\ttfamily, text=qqgray, inner sep=1.5pt},
    arr/.style={-{Stealth[length=1.8mm]}, draw=qqgray, line width=0.5pt},
    line/.style={draw=qqgray, line width=0.5pt},
  ]
  \draw[panel] (0.02, 0) rectangle (14.98, -3.2);
  \node[hdr] at (7.5, -0.3) {(a) Problem and program (dimensionless units)};

  \node[box, minimum width=19.5mm] (gin) at (1.095, -1.35) {DataGraph};
  \node[box, minimum width=19.5mm] (mat) at (1.095, -2.4)
    {np.ndarray\\[-1pt]{\scriptsize\rmfamily\color{qqgray}\begin{tabular}{@{}c@{}}
       Interaction\\matrix\end{tabular}}};
  \node[box, minimum width=36.2mm] (emb) at (4.23, -1.8)
    {{\footnotesize\rmfamily Embedders}\\[1pt]
     {\scriptsize\begin{tabular}{@{}l@{}}
       {\rmfamily\textbullet}~SpringLayoutEmbedder\\
       {\rmfamily\textbullet}~InteractionEmbedder\\
       {\rmfamily\textbullet}~BLaDE\\
       {\rmfamily\textbullet}~\dots
     \end{tabular}}};
  \node[box, minimum width=17.5mm] (reg) at (8.245, -1.8) {Register};
  \draw[arr] (gin.east) -- (gin.east -| emb.west);
  \draw[arr] (mat.east) -- (mat.east -| emb.west);
  \draw[arr] (emb.east) -- node[lab, above] {embed()} (reg.west);
  \draw[arr] (7.8, -1.15) -- (7.8, 0 |- reg.north);
  \node[lab, anchor=south] at (7.8, -1.15) {from\_coordinates()};

  \node[box, minimum width=17.5mm] (amp) at (10.215, -0.925) {Waveform};
  \node[opt, minimum width=17.5mm] (det) at (10.365, -1.675) {Waveform};
  \node[opt, minimum width=17.5mm] (pha) at (10.515, -2.175) {float};
  \node[opt, minimum width=17.5mm] (dmm) at (10.665, -2.675) {DMM};
  \node[box, minimum width=11.5mm] (drv) at (14.265, -1.8) {Drive};
  \coordinate (dbus) at (12.84, -1.8);
  \draw[line] (amp.east) -- node[lab, above] {amplitude} (dbus |- amp.east) -- (dbus);
  \draw[line] (det.east) -- node[lab, above] {detuning} (dbus |- det.east);
  \draw[line] (pha.east) -- node[lab, above] {phase} (dbus |- pha.east);
  \draw[line] (dmm.east) -- node[lab, above] {dmm} (dbus |- dmm.east) -- (dbus);
  \draw[arr] (dbus) -- (drv.west);

  \begin{scope}[yshift=3mm]
  \draw[panel] (0.02, -3.85) rectangle (3.65, -8.3);
  \draw[panel] (3.8, -3.85) rectangle (11.3, -8.3);
  \draw[panel] (11.45, -3.85) rectangle (14.98, -8.3);
  \node[hdr] at (1.835, -4.15)  {(b) Compilation};
  \node[hdr] at (7.55, -4.15)   {(c) Execution (physical units)};
  \node[hdr] at (13.215, -4.15) {(d) Postprocessing};

  \draw[line] (reg.south) -- (reg.south |- 0, -3.675);
  \draw[line] (drv.south) -- (drv.south |- 0, -3.675) -- (0.2, -3.675) -- (0.2, -5.65);

  \node[box, minimum width=29mm] (qp) at (2.0, -5.65) {QuantumProgram};
  \draw[arr] (0.2, -5.65) -- (qp.west);
  \node[box, minimum width=15mm] (dev) at (2.0, -7.55)
    {Device\\[-1pt]{\scriptsize\rmfamily\color{qqgray}\begin{tabular}{@{}c@{}}
       AnalogDevice,\\DigitalAnalogDevice, \dots\end{tabular}}};
  \draw[line] (qp.south -| 0.9, 0) -- (0.9, -6.75) -- (2.0, -6.75);
  \draw[line] (dev.north) -- (2.0, -6.75);
  \draw[arr] (2.0, -6.75) -- (3.1, -6.75) -- (qp.south -| 3.1, 0);
  \node[lab, above] at (2.0, -6.75) {compile\_to()};

  \node[box, minimum width=29mm] (loc) at (5.85, -4.75) {LocalEmulator};
  \node[box, minimum width=29mm] (rem) at (5.85, -5.65) {RemoteEmulator};
  \node[box, minimum width=29mm] (qpu) at (5.85, -6.4) {QPU};
  \draw[qqgray, densely dotted, rounded corners=2pt] (4.25, -5.2) rectangle (7.45, -6.85);
  \draw[line] (qp.east) -- (4.1, -5.65);
  \draw[arr] (4.1, -5.65) |- (loc.west);
  \draw[arr] (4.1, -5.65) -- (rem.west);
  \draw[arr] (4.1, -5.65) |- (qpu.west);
  \node[box, minimum width=32.5mm] (con) at (8.375, -7.55) {RemoteConnection};
  \draw[arr] (con.north -| 7.1, 0) -- (7.1, -6.85);
  \draw[arr, dashed] (con.west) -- (dev.east);
  \node[lab, above] at (5.25, -7.55) {from\_connection()};
  \node[box, minimum width=16.5mm] (job) at (9.625, -5.2) {Job};
  \node[box, minimum width=16.5mm] (res) at (9.625, -6.4) {Results};
  \draw[line] (loc.east) -| (7.8, -5.2);
  \draw[line] (rem.east) -- (7.45, -5.65) -| (7.8, -5.2);
  \draw[line] (qpu.east) -- (7.45, -6.4) -| (7.8, -5.2);
  \draw[arr] (7.8, -5.2) -- node[lab, above] {run()} (job.west);
  \draw[arr] (job.south) -- node[lab, right] {results()} (res.north);

  \node[box, minimum width=31mm, minimum height=27mm] (post) at (13.215, -6.15) {};
  \node[sub, anchor=south] at (post.north) {Final bitstring distribution};
  \draw[arr] (res.east) -- (res.east -| post.west);
  \foreach \g in {0.8, 1.6} {
    \draw[qqgray!35, densely dashed, thin] (11.9, -6.75 + \g) -- (14.53, -6.75 + \g);
  }
  \foreach \bits/\h [count=\i from 0] in {1010/1.6, 0101/1.48, 1000/0.27, 0010/0.20, 0100/0.16, 0001/0.12} {
    \pgfmathsetmacro{\x}{12.165 + 0.42*\i}
    \fill[qqblue] (\x - 0.13, -6.75) rectangle (\x + 0.13, -6.75 + \h);
    \node[rotate=90, anchor=east, font=\scriptsize\ttfamily, inner sep=1.5pt] at (\x, -6.75) {\bits};
  }
  \draw[qqgray, thin] (11.9, -6.75) -- (14.53, -6.75);
  \end{scope}
\end{tikzpicture}%
  \caption{Structure of the library, from the problem to the results.
    White boxes are classes or Python types, gray arrows combine objects, labels ending in \code{()} name a method and the others an argument, and dashed elements are optional; the light-teal panels are the four stages of a computation.
    (a)~Problem and program, in dimensionless units: a register is built from known qubit positions or by an embedder from a graph or an interaction matrix, and a drive from global amplitude and detuning waveforms, a phase value and a local detuning (\code{DMM}, detuning map modulator).
    (b)~Compilation: the register and the drive form a quantum program, which \code{compile\_to()} converts to the physical units of a device and checks against its constraints.
    (c)~Execution: the compiled program runs on a local emulator or, through a remote connection, on a remote emulator or a QPU (dotted frame); the connection also provides remote devices, like the two QPUs of this work.
    (d)~Postprocessing: the results hold the counts of the output bitstrings (teal histogram), a dictionary that the module \code{qoolqit.postprocessing} turns into observables.}
  \label{fig:architecture}
\end{figure}

Figure~\ref{fig:architecture} shows the main classes and the flow of a computation, panel by panel.
In panel (a), the problem is described in dimensionless units.
The register contains the
two-dimensional coordinates of the qubits, specified explicitly or obtained by embedding
a graph (Section~\ref{sec:dmm-embedding}), and gives access to the pairwise distances and
interactions. The drive contains the amplitude, the detuning and the phase. The time-dependent controls are written as waveforms, scalar
functions of time defined over a finite duration. Waveforms can be concatenated and rescaled.

The quantum program combines a register and a drive. It is the object that is compiled
and executed. Compilation is the step at which the hardware is taken into account. The device contains
the specification of a hardware model: its constraints, expressed in dimensionless units,
and the conversion factors of Eq.~\eqref{eq:invariants}. Compiling converts the program
to the physical units of the device and stores the resulting sequence in the program.

The backends execute a compiled program. Three are available, with a common interface: a
local emulator, a remote emulator and a QPU. A backend returns a job, which reports the
status of the execution. The results are retrieved from the job, with the sampled bitstrings and the values of the requested observables.

\section{Guided walkthrough}
\label{sec:walkthrough}

Let us follow the steps of Fig.~\ref{fig:architecture}, from the definition of a register
and a drive to the execution of a compiled program. We illustrate each step with a small example, the \textit{Rydberg blockade of two
atoms}~\cite{Urban2009,Gaetan2009}. The atoms are placed at unit distance,
so that their interaction is the unit of energy, and are driven on resonance with a
constant amplitude, either in the blockade regime or outside it. 

A second program, which we call the \textit{sweep program}, combines an amplitude pulse with a
detuning sweep on a ring of eight atoms. We use it to illustrate the composition of waveforms and the compilation to different devices.

\subsection{Register}
\label{sec:register}

A register is created from a list of coordinates, with the qubits labeled by the integers $0, 1, \dots$, or from a dictionary that maps labels to coordinates.
The register of the following example contains two atoms at unit distance:
\begin{lstlisting}[name=script]
from qoolqit import Register

register = Register.from_coordinates([(0, 0), (1, 0)])
distances = register.distances()          # one value per pair of atoms
interactions = register.interactions()
\end{lstlisting}
The last two lines return the distance $r_{ij}$ and the interaction
$J_{ij}$ of every pair, both equal to one here.
We recommend placing the closest pair of a register at unit distance: its interaction, $J = 1$, is then the unit of energy with both compiler profiles (Section~\ref{sec:compilation}).
In the default units this distance is the minimum one allowed by the device, so that the
pair has the largest available interaction.

\begin{figure}[htb]
  \centering
  \includegraphics[width=\textwidth]{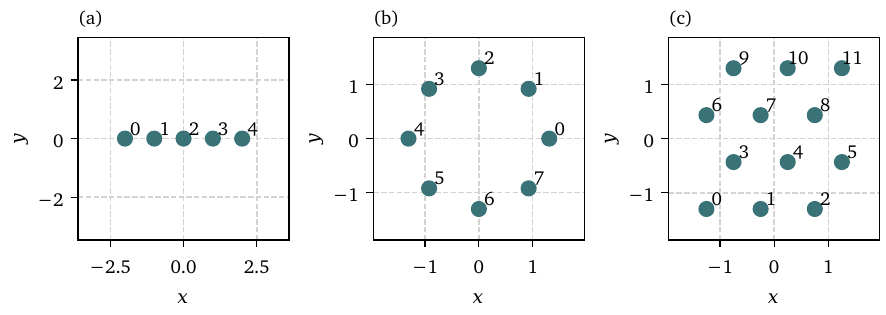}
  \caption{The registers of the code snippet of Section~\ref{sec:register}, in dimensionless
    units: (a) a line of five atoms, (b) a circle of eight atoms, (c) a triangular lattice
    with four rows of three atoms.
    The numbers are the qubit identifiers.
  In the three cases the smallest distance between two atoms is one.}
  \label{fig:register}
\end{figure}

Common geometries are available as class methods, with unit spacing by default:
\begin{lstlisting}[name=script]
chain = Register.line(5)
ring = Register.circle(8)
lattice = Register.triangular(rows=4, atoms_per_row=3)
lattice.min_distance()           # smallest distance between two atoms
lattice.max_radial_distance()    # largest distance from the origin
lattice.draw()
\end{lstlisting}
Square and rectangular arrangements are built in the same way, and a register can also
take the coordinates of the nodes of a graph (Section~\ref{sec:dmm-embedding}).
The two distances computed in the snippet are the geometric quantities that a device constrains (Section~\ref{sec:devices}).
The last line plots the register, and
Fig.~\ref{fig:register} shows the three registers of the code snippet.

\subsection{Waveforms and drive}
\label{sec:drive}

\begin{figure}[htb]
  \centering
  \includegraphics[width=\textwidth]{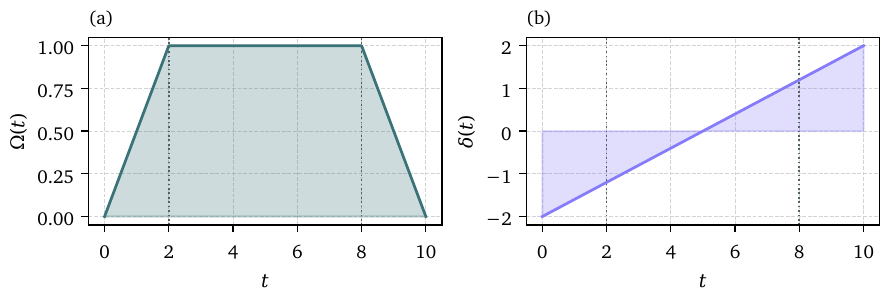}
  \caption{The drive of the sweep program, defined in Section~\ref{sec:drive}, against the
    dimensionless time $t$: (a) amplitude $\Omega(t)$ and (b) detuning $\delta(t)$.
  The dotted lines mark the boundaries between the three parts of the amplitude.}
  \label{fig:drive}
\end{figure}

A waveform is a function of the dimensionless time defined on an interval $[0, T]$, where
$T$ is its duration.
Waveforms are concatenated with the right-shift operator, and a drive is built from an
amplitude waveform, which must be non-negative, and from optional keyword arguments for
the detuning and for the phase:
\begin{lstlisting}[name=script]
from qoolqit import ConstantWaveform, Drive, RampWaveform

ramp_up = RampWaveform(2.0, 0.0, 1.0)  # duration, initial value, final value
plateau = ConstantWaveform(6.0, 1.0)   # duration, value
ramp_down = RampWaveform(2.0, 1.0, 0.0)
amplitude = ramp_up >> plateau >> ramp_down

detuning = RampWaveform(10.0, -2.0, 2.0)

sweep = Drive(amplitude=amplitude, detuning=detuning)
sweep.draw()
\end{lstlisting}
The result is the drive of the sweep program, shown in Fig.~\ref{fig:drive}.
The amplitude rises linearly to one, stays constant and returns to zero, with a total duration
of $10$.
The detuning is a single ramp of the same duration, from a negative to a positive value.
With unit spacing, this duration is ten times the inverse nearest-neighbor interaction.

We can multiply a waveform by a number, which rescales its values. Besides ramps and constants, the library includes piecewise linear waveforms, smooth
interpolations between given values and a Blackman window of given area.
When the detuning of a drive is omitted it is set to zero.
When the amplitude and the detuning have different durations, the shorter waveform is
extended with zeros.
Two drives with the same phase and without local detuning can be concatenated like waveforms.

The two drives of the blockade example have a constant amplitude and no detuning:
\begin{lstlisting}[name=script]
duration = 15.0
drive_blockade = Drive(amplitude=ConstantWaveform(duration, 0.3))
drive_free = Drive(amplitude=ConstantWaveform(duration, 2.0))
\end{lstlisting}

\subsection{Quantum program}
\label{sec:program}

A quantum program is created from a register and a drive:
\begin{lstlisting}[name=script]
from qoolqit import QuantumProgram

program_blockade = QuantumProgram(register, drive_blockade)
program_free = QuantumProgram(register, drive_free)
program_sweep = QuantumProgram(ring, sweep)
\end{lstlisting}
The snippet creates the two programs of the blockade example and the sweep program, which
pairs the circle of Fig.~\ref{fig:register}(b) with the drive of Fig.~\ref{fig:drive}.
At this stage a program is a description of the Hamiltonian of
Eq.~\eqref{eq:hamiltonian} and contains no reference to a device.

\subsection{Devices and units}
\label{sec:devices}

A device describes the hardware on which a program is meant to run.
It gives the constraints of the hardware in dimensionless units and the conversion
factors of Eq.~\eqref{eq:invariants}, accessed here for the predefined analog device:
\begin{lstlisting}[name=script]
from qoolqit import AnalogDevice, DigitalAnalogDevice

device = AnalogDevice()
device.specs        # constraints, in dimensionless units
device.converter    # conversion factors
\end{lstlisting}

Table~\ref{tab:devices} compares the predefined devices.
The maximum amplitude $\Omega_{\max}$ of the analog device is smaller than $J_{\max}$, and
therefore a drive is always weaker than the interaction between two atoms at the minimum
distance. Its maximum duration $T_{\max}$ is in units of $1/J_{\max}$.
The \textit{digital-analog} device uses a higher Rydberg level ($70$ instead of $60$) and a
smaller minimum distance, which makes $J_{\max}$ much larger. A program with
$\Omega \sim 1$ then needs a spacing larger than $r_{\min}$, which the maximum-energy
profile of Section~\ref{sec:compilation} selects. A third predefined device, \code{AnalogDeviceWithDMM}, has the same constraints as the analog
device and supports the local detuning of Section~\ref{sec:dmm-embedding}.

\begin{table}[htb]
  \centering\small
  \begin{tabular}{lcccccc}
    \toprule
    Device & $r_0$ ($\mu$m) & $E_0$ (rad/$\mu$s) & $\Omega_{\max}$ &
    $|\delta|_{\max}$ & $T_{\max}$ & $R_{\max}$ \\
    \midrule
    Analog & 5 & 55.406 & 0.227 & 2.268 & 332.4 & 7.6 \\
    Digital-analog & 4 & 1323.281 & 0.012 & 0.095 & none & 12.5 \\
    \bottomrule
  \end{tabular}
  \caption{Constraints of the predefined devices in their default dimensionless units:
    maximum amplitude $\Omega_{\max}$, maximum absolute detuning
    $|\delta|_{\max}$, maximum duration $T_{\max}$ and maximum distance
    of an atom from the origin of the coordinates $R_{\max}$.
    The first two columns give the default units of distance and of energy, which are
  $r_{\min}$ and $J_{\max}$.}
  \label{tab:devices}
\end{table}

The units of a device can be changed by giving the physical value of a new unit of energy
or of distance, in which case the three factors are updated consistently with
Eq.~\eqref{eq:invariants}, and they can be reset to the default:
\begin{lstlisting}[name=script]
device.set_energy_unit(1.0)    # unit of energy: 1 rad/us
omega_max = device.specs["max_amplitude"]    # maximum amplitude, in rad/us
device.set_distance_unit(6.0)    # unit of distance: 6 um
device.reset_converter()    # default units
\end{lstlisting}
With $E_0 = 1$ rad/$\mu$s the specification gives the maximum amplitude of the device in
rad/$\mu$s.
The third line sets $r_0 = 6\ \mu$m, which fixes $E_0$ and $t_0$ through
Eq.~\eqref{eq:invariants}, and the last line restores the default units.
The specification of a QPU is retrieved from the connection to the service that gives access to it, and the connection details depend on the service provider~\cite{PasqalCloud,PasqalProviders}:
\begin{lstlisting}[style=noexec]
from pasqal_cloud import PasqalCloudConnection
from qoolqit import Device

connection = PasqalCloudConnection(username=..., password=..., project_id=...)
connection.fetch_available_devices()    # dictionary of the available devices
qpu_device = Device.from_connection(connection, name=...)
\end{lstlisting}

\subsection{Compilation}
\label{sec:compilation}

Compiling a program to a device converts its dimensionless parameters to the physical units
of that device and produces a Pulser sequence~\cite{Silverio2022}. The conversion is the
rescaling of Eq.~\eqref{eq:rescaling}, so the physical content of the program does not
depend on the device. The compiled sequence is stored in the program, and an error is
raised when the program cannot be realized.

\begin{figure}[htb]
  \centering
  \includegraphics[width=\textwidth]{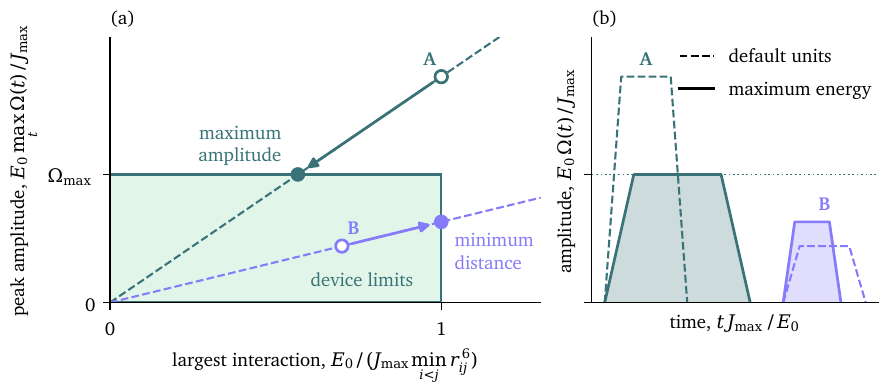}
  \caption{Unit of energy selected by the maximum-energy profile, Eq.~\eqref{eq:max-energy}.
    (a) A program is a point in the plane of its largest interaction and of its peak
    amplitude, both in physical units divided by $J_{\max}$, and the shaded region is the
    one allowed by the analog device.
    Each arrow goes along the dashed line of its program, from the default units,
    $E_0 = J_{\max}$ (empty circles), to the unit selected by the profile (filled circles).
    The program A is limited by the maximum amplitude, the program B by the minimum distance.
    (b) Amplitude of the drive of the two programs against the physical time, in the default
    units (dashed lines) and in the units selected by the profile (solid lines).
    The drive of A becomes weaker and longer, the drive of B stronger and shorter, and the
    area under each curve is unchanged.
    The dotted line marks $\Omega_{\max}$, and A and B are illustrative programs.}
  \label{fig:profile}
\end{figure}

The conversion follows one of two profiles.
The \textbf{default profile} uses the current conversion factors of the device, so that with the
default factors a distance $r = 1$ becomes $r_{\min}$ and an amplitude
$\Omega$ becomes $\Omega J_{\max}$, and the program must satisfy the constraints of
Table~\ref{tab:devices}.
It is the appropriate choice when the physical values are fixed through the conversion factors, for example to reproduce a given experiment or to keep the atoms in place while the amplitude is scanned, since with the maximum-energy profile, described below, each amplitude gives a different spacing.
All the examples of this paper have an amplitude above $\Omega_{\max} = 0.227$ at unit spacing, and are therefore compiled with the maximum-energy profile.
The \textbf{maximum-energy profile} (\code{profile="max\_energy"}) uses the rescaling of Eq.~\eqref{eq:rescaling} to select the largest unit of energy that the device can realize, which gives the shortest duration and the least exposure to the decoherence of the hardware:
\begin{equation}
  \label{eq:max-energy}
  E_0 = J_{\max}\, \min\left( \frac{\Omega_{\max}}{\max_{t} \Omega(t)},\;
  \min_{i<j} r_{ij}^{\,6} \right) ,
\end{equation}
where $\Omega_{\max}$ is the maximum amplitude of the device in its default units
(Table~\ref{tab:devices}) and the second term is the inverse of the largest interaction of
the register.
The units of time and of distance follow from Eq.~\eqref{eq:invariants}.
Figure~\ref{fig:profile} illustrates this choice.
A change of $E_0$ moves a program along a line through the origin in the plane of its
largest interaction and its peak amplitude, and the profile takes it to the boundary of the
region allowed by the device.
The program stops either at the maximum amplitude, with the atoms further apart than
$r_{\min}$, or at the minimum distance, with an amplitude below the maximum.
Since $E_0\, t_0$ is fixed, the duration of the compiled sequence scales as $1/E_0$ (Fig.~\ref{fig:profile}(b)).
For a device without a maximum amplitude or without a minimum distance, the values $4\pi$ rad/$\mu$s and $5\ \mu$m are used in their place.

The detuning, the duration and the size of the register are then checked against the
device: with $\alpha = E_0 / J_{\max}$ the factor of Eq.~\eqref{eq:rescaling}, the limits of
Table~\ref{tab:devices} become
\begin{equation}
  \label{eq:max-energy-limits}
  T \leq \alpha\, T_{\max} , \qquad
  \alpha\, |\delta| \leq |\delta|_{\max} , \qquad
  R \leq \alpha^{1/6} R_{\max} ,
\end{equation}
where $T$ is the duration of the program, $|\delta|$ its largest detuning and $R$ the
largest distance of an atom from the origin.
When the amplitude is the limit, $\alpha = \Omega_{\max} / \Omega$ for a peak amplitude
$\Omega$, and these are bounds on $\Omega\, T$, on $|\delta| / \Omega$ and on $R / r_b$,
with $r_b$ the blockade radius.

The two programs of the blockade example are compiled with this profile:
\begin{lstlisting}[name=script]
program_blockade.compile_to(device, profile="max_energy")
program_free.compile_to(device, profile="max_energy")
\end{lstlisting}
Both are limited by the maximum amplitude, thus the atoms are further apart in the program
with the larger amplitude. Durations are rounded up to a multiple of the time resolution of
the device, and a compiled sequence can be slightly longer than the program.

For comparison, the following Pulser code produces the sequence of \code{program\_blockade} on the analog device.
The program is limited by the maximum amplitude, so that Eq.~\eqref{eq:max-energy} gives $E_0 = J_{\max}\,\Omega_{\max}/0.3$, the physical maximum amplitude divided by $0.3$.
The distance between the atoms and the duration then follow from Eq.~\eqref{eq:invariants}, and the duration is rounded up to the time resolution of the device:
\begin{lstlisting}[style=noexec]
import numpy as np
from pulser import Pulse, Register, Sequence
from pulser.devices import AnalogDevice

channel = AnalogDevice.channels["rydberg_global"]
energy = channel.max_amp / 0.3                                  # E_0, in rad/us
distance = (AnalogDevice.interaction_coeff / energy) ** (1 / 6) # r_0, in um
duration = 15.0 * 1000 / energy                                 # t_0 T, in ns
duration = int(np.ceil(duration / channel.clock_period)) * channel.clock_period

register = Register.from_coordinates([(0, 0), (distance, 0)], prefix="q")
sequence = Sequence(register, AnalogDevice)
sequence.declare_channel("rydberg", "rydberg_global")
sequence.add(Pulse.ConstantPulse(duration, channel.max_amp, 0.0, 0.0), "rydberg")
\end{lstlisting}
The distance, the amplitude and the duration in this code are specific to the device, while the QoolQit program of Section~\ref{sec:program} is the same for every device.

\begin{figure}[htb]
  \centering
  \includegraphics[width=\textwidth]{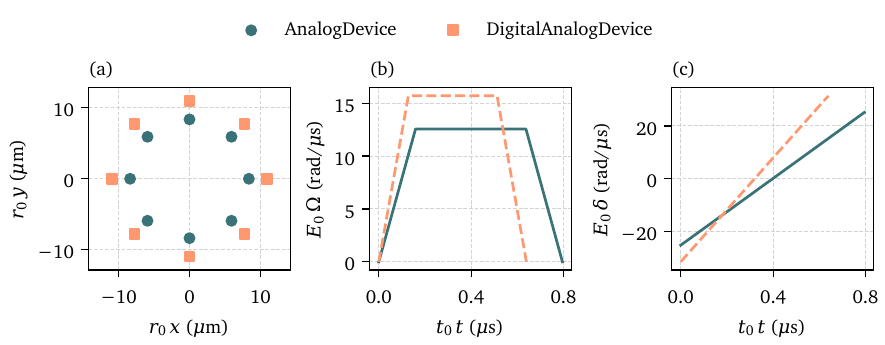}
  \caption{The sweep program (the register of Fig.~\ref{fig:register}(b) with the
    drive of Fig.~\ref{fig:drive}) compiled with the maximum-energy profile to the analog
    device (circles, solid lines) and to the digital-analog device (squares, dashed
    lines), in physical units: (a) positions of the atoms, (b) amplitude and (c) detuning
    of the drive.
  The units $r_0$, $E_0$ and $t_0$ are those selected by the profile for each device.}
  \label{fig:compilation}
\end{figure}

The same program can be compiled to several devices, and the physical duration of the
compiled sequence can be set independently of the energy scale:
\begin{lstlisting}[name=script]
program_sweep.compile_to(DigitalAnalogDevice(), profile="max_energy")
program_sweep.compile_to(device, profile="max_energy")
duration_ns = program_sweep.compiled_sequence.get_duration()
program_sweep.draw(compiled=True)

program_sweep.compile_to(
    device, profile="max_energy", device_max_duration_ratio=0.5
)
stretched_ns = program_sweep.compiled_sequence.get_duration()
\end{lstlisting}
Figure~\ref{fig:compilation} shows the sweep program after the first two compilations.
The physical distances, amplitudes and durations differ between the two devices, and the
dimensionless Hamiltonian is the same.

In some protocols, adiabatic sweeps for instance, one wants to use all the time that the
device makes available, or a given fraction of it. For this purpose both profiles accept
the argument \code{device\_max\_duration\_ratio}, a number in $(0, 1]$, used in the last
compilation of the snippet. The positions, amplitudes and detunings chosen by the profile
are kept, and only the duration of the pulses is changed. The compiled program then depends
on the device and is no longer portable.

\subsection{Execution and results}
\label{sec:execution}

A compiled program is executed by a backend.
The local emulator integrates the dynamics on the local machine, by default with
QuTiP~\cite{Johansson2012,Johansson2013,Lambert2026}.
The emulation is configured with the observables to compute and the times at which they
are evaluated~\cite{Bidzhiev2025}, given as fractions of the total duration:
\begin{lstlisting}[name=script]
import numpy as np
from qoolqit.execution import (BitStrings, CorrelationMatrix, EmulationConfig,
                               LocalEmulator, Occupation)

fractions = np.linspace(0.0, 1.0, 301).tolist()    # fractions of the duration
config = EmulationConfig(
    observables=[
        Occupation(evaluation_times=fractions),
        CorrelationMatrix(evaluation_times=fractions),
        BitStrings(num_shots=1000),
    ]
)
emulator = LocalEmulator(emulation_config=config)
results = emulator.run(program_blockade).results()

occupation = np.array(results.occupation)                # <n_i>, shape (301, 2)
p_11 = np.array(results.correlation_matrix)[:, 0, 1]     # <n_0 n_1>
p_1 = occupation.sum(axis=1) - 2 * p_11                  # P_01 + P_10
times = duration * np.array(results.get_result_times("occupation"))
counts = results.final_bitstrings    # Counter of bitstrings, 1000 shots
\end{lstlisting}
Further observables, such as the energy and the fidelity with a given state,
are listed in the documentation.
The bitstrings are sampled from the final state with the statistics of an ideal
projective measurement, including shot noise but no measurement errors, and are
ordered as the qubits of the register.

Running a program returns a job, which for the local emulator is already complete.
The values of an observable are accessed through its tag, and its evaluation times are
returned as fractions of the duration, which the snippet multiplies by the duration of the program.

\begin{figure}[htb]
  \centering
  \includegraphics[width=\textwidth]{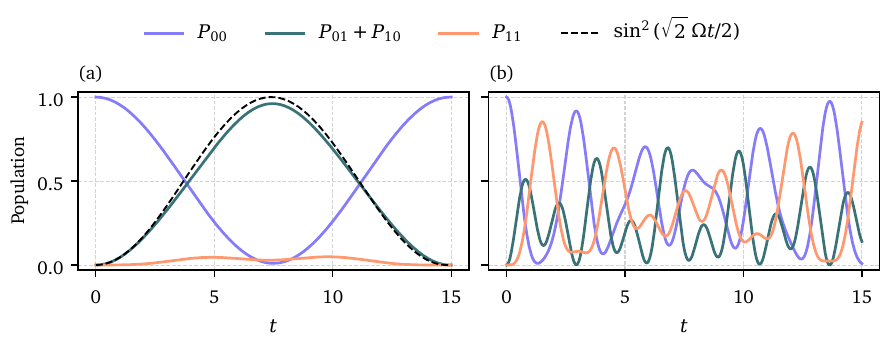}
  \caption{Populations of two atoms at distance $r = 1$ driven with a constant
    amplitude, as a function of the dimensionless time: (a) $\Omega = 0.3$,
    blockade regime, and (b) $\Omega = 2$.
    The programs are compiled to the analog device and run on the local emulator.
    $P_{00}$ and $P_{11}$ are the populations of the states with zero and two excitations
    and $P_{01} + P_{10}$ is the population of the states with one excitation.
  The dashed line in (a) is the oscillation of an ideally blockaded pair.}
  \label{fig:blockade}
\end{figure}

Figure~\ref{fig:blockade} shows the populations of the two programs, obtained
from the occupations and the correlation matrix.
For $\Omega = 0.3$ the doubly excited state remains almost empty, and the pair
oscillates between $|00\rangle$ and $(|01\rangle + |10\rangle)/\sqrt{2}$ with the
collective frequency $\sqrt{2}\,\Omega$~\cite{Gaetan2009}, with small deviations
from the ideal blockade due to the finite ratio $\Omega/J = 0.3$.
For $\Omega = 2$ the drive overcomes the interaction and $|11\rangle$ is populated.

\subsection{Emulators, noise and QPUs}
\label{sec:backends}

The local emulator can use three backends, selected by name with the argument \code{backend\_type}.
The default one, \code{"qutip"}, is the QuTiP-based emulator available in Pulser~\cite{Silverio2022}, suited to small registers.
The state-vector and the matrix-product-state backends, \code{"emu\_sv"} and \code{"emu\_mps"}~\cite{Bidzhiev2025}, are installed with the optional dependencies. The state-vector backend is exact, with a cost that grows exponentially with the number of atoms. The matrix-product-state backend extends the emulation to larger registers by bounding the entanglement that the state can carry~\cite{Collura2024}, an approximation that remains accurate as long as the entanglement generated by the program is moderate.
The same emulators are available as remote backends, which require a connection such as
the one created in Section~\ref{sec:devices} and take the same configuration as the local ones.
An emulation can also include the noise of the hardware: a device retrieved from a
connection carries the noise model of the corresponding QPU, and an option of the
configuration applies this model to the programs compiled to that device.
A QPU is used through the same interface, with the number of repetitions of the program:
\begin{lstlisting}[style=noexec]
from qoolqit.execution import QPU, RemoteEmulator

program_blockade.compile_to(qpu_device, profile="max_energy")
noisy_config = EmulationConfig(
    observables=config.observables, prefer_device_noise_model=True
)
remote_emulator = RemoteEmulator(
    backend_type="emu_mps",
    connection=connection,
    emulation_config=noisy_config,
)
results = remote_emulator.run(program_blockade).results()    # waits for the job

qpu = QPU(connection=connection, num_shots=500)
job = qpu.run(program_blockade)
\end{lstlisting}
A remote job runs asynchronously, and asking for its results waits for its completion.
A job can also be retrieved in a later session, after the connection has been created again, from its identifiers saved at submission:
\begin{lstlisting}[style=noexec]
from qoolqit.execution import get_batch_id, retrieve_remote_job

job_id, batch_id = job.job_id(), get_batch_id(job)    # saved at submission
job = retrieve_remote_job(connection, job_id, batch_id=batch_id)    # in a new session
status = job.get_status()    # e.g. PENDING, RUNNING, DONE
results = job.results()
\end{lstlisting}
A program sent to a QPU must have been compiled to the device of that QPU, and its results
are the measured bitstrings, so that an analysis written in terms of bitstrings applies to
emulated and to measured data.

\subsection{Local detuning and problem embedding}
\label{sec:dmm-embedding}

\paragraph{Local detuning.}
The term $\epsilon_i \Delta(t)$ of Eq.~\eqref{eq:hamiltonian} is a
detuning whose strength varies from atom to atom.
It is defined with a detuning map modulator, which takes a waveform
$\Delta(t) \leq 0$ and weights $\epsilon_i \in [0, 1]$ indexed by the qubits of the register:
\begin{lstlisting}[name=script]
from qoolqit import AnalogDeviceWithDMM
from qoolqit.drive import DetuningMapModulator

dmm = DetuningMapModulator(
    waveform=ConstantWaveform(10.0, -1.0), weights={0: 1.0, 1: 0.0, 2: 0.5}
)
local_drive = Drive(amplitude=ConstantWaveform(10.0, 0.5), dmm=dmm)
program_dmm = QuantumProgram(Register.line(3), local_drive)
program_dmm.compile_to(AnalogDeviceWithDMM(), profile="max_energy")
\end{lstlisting}
The target device must support local detuning, as the device of the snippet does.
Local detuning gives each atom its own energy offset, which is used for instance to
encode the weights of the nodes of a graph~\cite{deOliveira2025}.

\paragraph{Graphs and embedding.}
Many problems addressed with analog neutral-atom processors are defined on a graph, and
the relation between the blockade and unit-disk graphs~\cite{Clark1990} is at the basis
of several algorithms~\cite{Pichler2018,Ebadi2022,Dalyac2024}.
In a unit-disk graph two nodes are connected when their distance is smaller than a given
radius, and with the blockade radius the excited atoms of a low-energy state form an
independent set of the graph.
The graph class of the library extends that of NetworkX~\cite{Hagberg2008} with the
coordinates and the weights of the nodes, and a graph with coordinates can be converted to
a register.

An embedder assigns coordinates to the nodes of a problem so that the interactions between the atoms reproduce its structure.
The spring-layout embedder suits problems defined by the connectivity of a graph: it places the nodes with the force-directed algorithm of Fruchterman and Reingold~\cite{Fruchterman1991}, which targets the distances between connected nodes.
The matrix embedders suit problems defined by weighted couplings, such as the quadratic unconstrained binary optimization problems of qubo-solver~\cite{QuboSolver}: they look for coordinates such that the interactions $1/r_{ij}^{\,6}$ approximate the off-diagonal elements of a symmetric matrix $Q$, while its diagonal elements are set through the detuning and the local detuning of the drive.
The quality of an embedding is therefore measured by the relative error $\| Q - J \| / \| Q \|$, where $J$ is the interaction matrix of the register, the diagonal of $Q$ is set to zero and $\| \cdot \|$ is the Frobenius norm.
The interaction embedder minimizes this error with a general-purpose optimizer of SciPy~\cite{Virtanen2020}, by default the Nelder--Mead method.
BLaDE~\cite{deTerrasson2026} is a force-directed algorithm designed for this problem: the displacement of each pair of atoms is weighted by the error on its interaction, and the positions are temporarily optimized in additional dimensions to escape local minima.
It can also bound the ratio between the largest distance of an atom from the center and the smallest distance between two atoms, as a device requires; for the analog device this ratio is $R_{\max} = 7.6$ in the units of Table~\ref{tab:devices}.
Ref.~\cite{deTerrasson2026} compares the accuracy of BLaDE with that of other embedders, among which a greedy placement on the sites of a lattice~\cite{Naghmouchi2024} and a neural-network embedder~\cite{Vercellino2022}, and finds it the most accurate in most cases; we refer to that work for the benchmarks.
The following snippet embeds a random graph with the spring-layout embedder and a $3 \times 3$ matrix with the interaction embedder:
\begin{lstlisting}[name=script]
from qoolqit.embedding import (InteractionEmbedder, InteractionEmbedderConfig,
                               SpringLayoutConfig, SpringLayoutEmbedder)
from qoolqit.graphs import DataGraph

graph = DataGraph.random_er(n=7, p=0.3, seed=3)   # edges only, no coordinates
embedded = SpringLayoutEmbedder(SpringLayoutConfig(seed=1)).embed(graph)
embedded.rescale_coords(spacing=1.0)              # closest pair at distance 1
register_graph = Register.from_graph(embedded)

matrix = np.array([[0.0, 1.0, 0.3], [1.0, 0.0, 0.6], [0.3, 0.6, 0.0]])
embedder = InteractionEmbedder(InteractionEmbedderConfig(seed=0))
register_matrix = Register.from_graph(embedder.embed(matrix))
\end{lstlisting}
Since the interactions are positive and decay as $r^{-6}$ in two dimensions, and the local detuning can only lower the detuning, only a subset of the optimization problems can be embedded exactly.
For problems on graphs outside this subset, the gadgets of Refs.~\cite{Nguyen2023,cazals2025quantum} encode the connectivity in larger registers.
Embedded graphs are also the input of quantum feature maps for machine learning on graphs~\cite{Henry2021,Albrecht2023,Djellabi2025}.

\section{Applications}
\label{sec:applications}

The applications of this section are run on two of Pasqal's Orion quantum processors, \code{FRESNEL\_CAN1} in Canada and \code{FRESNEL\_SA1} in Saudi Arabia, the names under which they are available on Pasqal Cloud; we call them FC1 and FS1 for short.
Their noise model is characterized in Ref.~\cite{Dalyac2026}.
The programs of both applications are compiled with the maximum-energy profile, are limited by the maximum
amplitude of the device and satisfy the limits of Eq.~\eqref{eq:max-energy-limits}.

Measurement errors are mitigated for each device: in the notation of Ref.~\cite{Dalyac2026}, an atom in the ground state is measured in the Rydberg state with probability $\varepsilon$, and an atom in the Rydberg state is measured in the ground state with probability $\varepsilon'$.
The occupations $\langle \hat{n}_i \rangle$ and the correlations $\langle \hat{n}_i \hat{n}_j \rangle$ are obtained by inverting the effect of these errors, assumed independent between atoms, as derived in Ref.~\cite{Dalyac2026}.
This inversion is implemented in the module \code{qoolqit.postprocessing}; in the following snippet, the two probabilities come from the noise model of the device, and \code{counts} holds the bitstrings measured on it:
\begin{lstlisting}[style=noexec]
from qoolqit.postprocessing import (
    correlation_matrix_from_bitstrings,
    occupation_from_bitstrings,
)

noise_model = connection.fetch_available_devices()[qpu_device.name].default_noise_model
errors = dict(p_false_pos=noise_model.p_false_pos, p_false_neg=noise_model.p_false_neg)
occupation = occupation_from_bitstrings(counts, **errors)            # <n_i>
correlations = correlation_matrix_from_bitstrings(counts, **errors)  # <n_i n_j>
\end{lstlisting}

\subsection{Antiferromagnetic state on a triangular lattice}
\label{sec:afm}

Rydberg atoms on a triangular lattice with a blockade between nearest neighbors have an
ordered phase of density $\langle \hat{n} \rangle = 1/3$, in which one of the three
sublattices is excited~\cite{Scholl2021}.
Such a state can be prepared by sweeping the detuning from a negative to a positive value
at finite amplitude~\cite{Pohl2010,Schauss2015}, with a drive of the kind shown in
Fig.~\ref{fig:drive}.
The sweep starts at negative detuning, where the state with all atoms in the ground state
has the lowest energy, and ends at positive detuning, where excitations are favored and
the blockade limits their density.
When the sweep is slow compared with the inverse of the energy gap, the state follows the
instantaneous ground state into the ordered phase.
In QoolQit the program combines a triangular register and a drive made of composed
waveforms.
The occupation and the correlation matrix give the density and the spatial correlations
of the final state.

\begin{figure}[!htb]
  \centering
  \includegraphics[width=\textwidth]{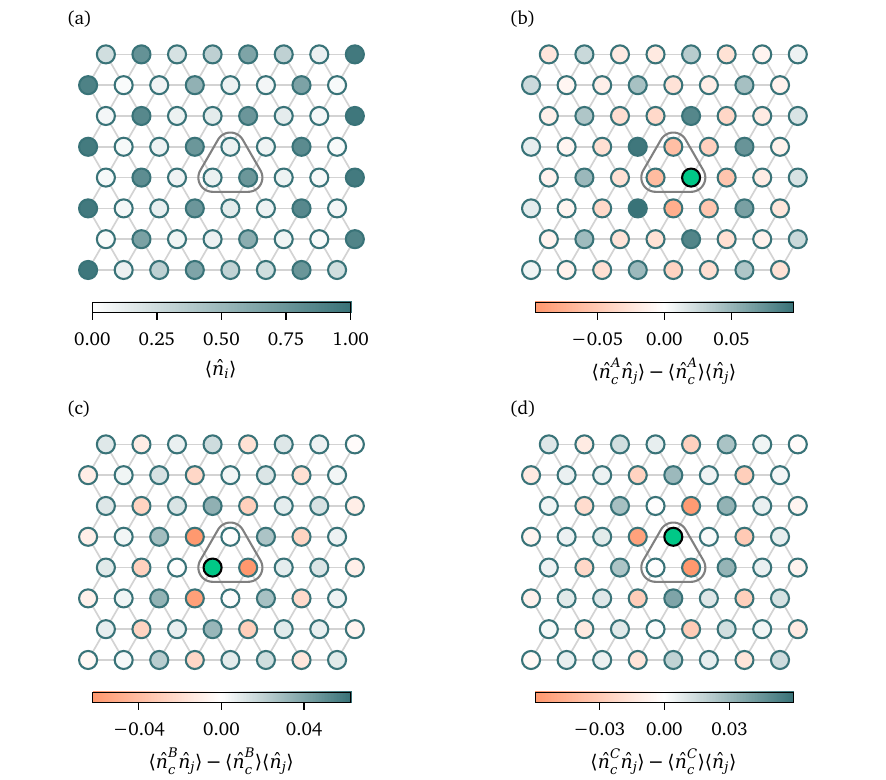}
  \caption{State at the end of the sweep, measured on FC1 with a triangular register of
    64 atoms.
    (a) Occupation of every atom.
    (b)--(d) Connected correlations between one atom $c$, drawn in green, and every other
    atom $j$, where $c$ is the atom of the sublattice $A$, $B$ and $C$ (superscript of $\hat{n}_c$) in the triangle of
    neighbors outlined in gray, and $A$ is the sublattice that orders.
    The lines join neighboring atoms.
  The data are obtained from 4096 repetitions with measurement-error mitigation.}
  \label{fig:antiferromagnet}
\end{figure}

We run this protocol on a QPU with a triangular register of 8 rows of 8 atoms.
The drive is
\begin{equation}
  \label{eq:afm-drive}
  \Omega(t) =
  \begin{cases}
    \Omega_0\, t / \tau , & 0 \le t < \tau , \\
    \Omega_0 , & \tau \le t \le T - \tau , \\
    \Omega_0\, (T - t) / \tau , & T - \tau < t \le T ,
  \end{cases}
  \qquad
  \delta(t) =
  \begin{cases}
    -\delta_0 , & 0 \le t < \tau , \\
    \delta_0 \left[ \dfrac{2 (t - \tau)}{T - 2 \tau} - 1 \right] , & \tau \le t \le T - \tau , \\
    \delta_0 , & T - \tau < t \le T ,
  \end{cases}
\end{equation}
with $\Omega_0 = 0.4$, $\delta_0 = 1$, $\tau = 8$ and $T = 126$. In QoolQit the program reads
\begin{lstlisting}[name=script]
from qoolqit import PiecewiseLinearWaveform

rise, sweep = 8.0, 110.0    # durations of the ramps and of the sweep
amplitude_afm = (RampWaveform(rise, 0.0, 0.4) >> ConstantWaveform(sweep, 0.4)
                 >> RampWaveform(rise, 0.4, 0.0))
detuning_afm = PiecewiseLinearWaveform(
    [rise, sweep, rise], [-1.0, -1.0, 1.0, 1.0]
)
program_afm = QuantumProgram(
    Register.triangular(rows=8, atoms_per_row=8),
    Drive(amplitude=amplitude_afm, detuning=detuning_afm),
)
\end{lstlisting}
At the end of the sweep the amplitude vanishes, and the state of lowest energy minimizes the classical energy $\sum_{i<j} J_{ij}\, n_i n_j - \delta \sum_i n_i$, with $n_i \in \{0,1\}$ and $\delta = 1$.
Exciting a neighbor of an excited atom costs $J=1$, which cancels the gain $\delta$, and the interactions with the more distant excited atoms make it unfavorable, while two excited atoms at distance $\sqrt{3}$ interact only with $J=1/27$.
The state of lowest energy therefore contains the largest number of excitations such that no two neighboring atoms are excited, and corresponds to a maximum independent set (MIS) of the unit-disk graph of the register, in which each atom is connected to its nearest neighbors.
The preparation of the antiferromagnetic state is thus an instance of the protocol used to solve the MIS problem on unit-disk graphs with Rydberg atoms~\cite{Pichler2018,Ebadi2022}, and the program differs from an optimization program only in the choice of the register.
For the register of Fig.~\ref{fig:antiferromagnet}, the MIS is unique.

On a finite register the three sublattices are not equivalent.
The atoms at the edges have fewer neighbors and, as noted in Section~\ref{sec:model}, feel
a larger longitudinal field than those inside.
They are excited first during the sweep, and they select the sublattice that orders, which
we call $A$, while $B$ and $C$ are the other two. The sublattice $A$ contains 24 atoms, three in each row, against 20 for $B$ and $C$, and is the MIS of the register.

Figure~\ref{fig:antiferromagnet}(a) shows the occupation of every atom after the sweep.
The atoms of $A$ with six neighbors are found in the Rydberg state with probability $0.73$,
and those of $B$ and $C$ with probability $0.08$.
Averaged over the three sublattices, the occupation of the atoms with six neighbors is
$0.30$, close to the value $1/3$ of the ordered state, in which one atom out of three is
excited.

Figures~\ref{fig:antiferromagnet}(b)--(d) show the connected correlations $\langle \hat{n}_c
\hat{n}_j \rangle - \langle \hat{n}_c \rangle \langle \hat{n}_j \rangle$ between one atom
$c$ and all the others, for the three atoms of a triangle at the center of the register,
one on each sublattice.
In the state with the atoms of $A$ in the Rydberg state and all the others in the ground
state these correlations vanish, so that the maps show how the prepared state deviates from it.
In the three maps the correlations are negative with the nearest neighbors of $c$, as
imposed by the blockade, and positive with the atoms of its own sublattice around it.
When an atom of $B$ or $C$ is excited, the atoms of its sublattice at distance $\sqrt{3}$
are excited about four times more often than on average.
The deviations from the ordered state are thus small domains of another sublattice, left by the finite duration of the sweep, and the correlations fade within a few lattice spacings.
The atoms at the edges, held by the larger field that they feel, are almost always in the
same state, which is why their correlations with the atoms at the center are weak.

\begin{figure}[!htb]
  \centering
  \includegraphics[width=\textwidth]{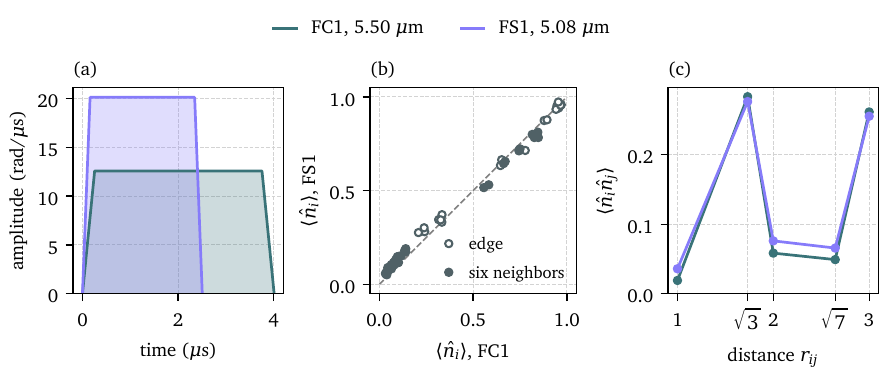}
  \caption{The program of Fig.~\ref{fig:antiferromagnet} run on two QPUs, FC1 and FS1.
    (a) Amplitude of the program compiled for each device with the maximum-energy profile;
    the shaded areas under the two curves are equal.
    The legend gives the distance between neighboring atoms.
    (b) Occupation of each of the 64 atoms on FS1 against its occupation on FC1, for the
    atoms with six neighbors (filled) and for those at the edges (empty).
    The dashed line is the diagonal.
    (c) Correlations $\langle \hat{n}_i \hat{n}_j \rangle$ averaged over the pairs of atoms
    at the distance $r_{ij}$, in units of the distance between neighbors, with the colors
    of (a).
    The data are obtained from 4096 repetitions on each QPU with the measurement-error mitigation of each device.
    The statistical errors are smaller than the symbols.}
  \label{fig:devices}
\end{figure}

The same program is then run on FS1.
Only the device given to the compiler changes.
At the time of the runs, FS1 allowed a larger amplitude than FC1, so that the maximum-energy profile selects a larger
unit of energy, as described in Section~\ref{sec:compilation}.
Figure~\ref{fig:devices}(a) shows the amplitude of the two compiled programs: on FS1 the
atoms are closer and the program lasts $2.5\ \mu$s, against $4.0\ \mu$s on FC1.
In the units of the program the two sequences are the same.
The two QPUs thus realize the same ideal Hamiltonian, and any difference in their results comes from the noise of each device~\cite{Dalyac2026}.
Figure~\ref{fig:devices}(b) compares the occupation of each atom on the two processors,
with the measurement errors of each of them mitigated.
The points lie close to the diagonal, for the atoms at the edges as for those inside the register: the occupations on the two processors agree within about $0.07$, atom by atom.
Figure~\ref{fig:devices}(c) shows the correlations $\langle \hat{n}_i \hat{n}_j \rangle$
averaged over the pairs of atoms at the same distance.
On both processors they are small between nearest neighbors and large at the distances
$\sqrt{3}$ and $3$, which separate atoms of the same sublattice.
At the other distances, between atoms of different sublattices, they are slightly larger on
FS1, which indicates more defects in the state prepared there.

\subsection{Quench on an Ising chain and spreading of correlations}
\label{sec:quench}

As a second application, we turn to the opposite limit of the slow sweep of Section~\ref{sec:afm}.
After a sudden change of the Hamiltonian, called a quench, correlations in a system with short-range
interactions spread at a finite velocity and are confined within a light
cone~\cite{Lieb1972,Cheneau2012}.
The growth of correlations in space and time has been observed with Rydberg atoms in
Ref.~\cite{Lienhard2018}.

We consider a chain of atoms in the state $|0\rangle^{\otimes N}$, driven at constant
amplitude and detuning. The dimensionless time of Section~\ref{sec:model} is the natural
variable for this problem, since it measures the duration in units of the interaction
between neighboring atoms. To emulate a long chain we rely on the matrix-product-state
backend~\cite{Bidzhiev2025} of Section~\ref{sec:backends}.

A constant drive on equally spaced atoms realizes an Ising chain: four times the Hamiltonian
of Eq.~\eqref{eq:ising} is
\begin{equation}
  \label{eq:quench}
  4 H =
  \sum_{i<j} J_{ij}\, \hat{\sigma}^z_i \hat{\sigma}^z_j
  + h_x \sum_i \hat{\sigma}^x_i
  - h_z \sum_i \hat{\sigma}^z_i ,
  \qquad
  h_x = 2 \Omega , \quad
  h_z = \sum_{j \neq i} J_{ij} - 2 \delta ,
\end{equation}
up to a constant, with a transverse field $h_x$ and a longitudinal field $h_z$. Since
Eq.~\eqref{eq:quench} is $4H$, the evolution of the program over the time $t$ is the
evolution of this chain over the time $t/4$.
On a ring with $r = 1$ between neighbors all atoms are equivalent, so that $h_z$ is
uniform and the correlations can be averaged over the position $i$.
The coupling between neighbors is 1.
The programs of a quench follow from Eq.~\eqref{eq:quench}, one program for each time, here
for $h_x = 1$ and $h_z = -0.5$:
\begin{lstlisting}[name=script]
ring = Register.circle(32)    # r = 1 between neighbors
h_x, h_z = 1.0, -0.5
delta = (ring.interaction_matrix()[0].sum() - h_z) / 2    # from h_z
programs_quench = [
    QuantumProgram(ring, Drive(amplitude=ConstantWaveform(t, h_x / 2),
                               detuning=ConstantWaveform(t, delta)))
    for t in np.linspace(0.5, 20.0, 40)
]
\end{lstlisting}

\begin{figure}[htb]
  \centering
  \includegraphics[width=\textwidth]{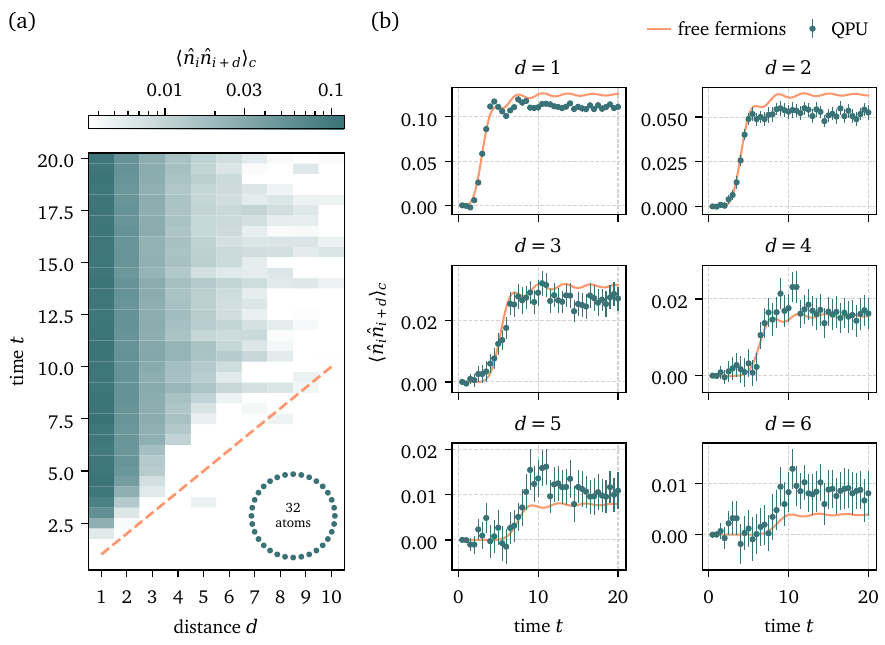}
  \caption{Connected correlations $\langle \hat{n}_i \hat{n}_{i+d} \rangle_c$ after a
    quench with $h_x = 1$ and $h_z = 0$, measured on FC1 with a ring of 32 atoms and
    averaged over the position $i$.
    (a) Correlations as a function of the distance $d$ and of the time $t$, with
    logarithmic colors; values below the average error bar are white.
    The dashed line is the light cone $t = d$, and the sketch in the lower right corner
    shows the register.
    (b) Correlations at $d = 1, \dots, 6$ as a function of time, measured (points) and
    computed with free fermions for a chain with coupling between nearest neighbors only (lines).
    Each point is obtained from 1000 repetitions with measurement-error mitigation.
    The error bars are two standard deviations of the shot noise, estimated by
  resampling the measured bitstrings.}
  \label{fig:lightcone}
\end{figure}

Figure~\ref{fig:lightcone} shows the quench without longitudinal field measured on FC1
with a ring of 32 atoms, for $h_x = 1$.
The program is run for a sequence of durations up to $t = 20$.
At each time, the connected correlations $\langle \hat{n}_i \hat{n}_j \rangle_c = \langle \hat{n}_i \hat{n}_j \rangle - \langle \hat{n}_i \rangle \langle \hat{n}_j \rangle$ are obtained from the correlation matrix and the occupation.
The pulses are switched by the electro-optic modulator of the device, whose rise time is
short on the time scale of the dynamics, so that the quench is sudden to a good approximation.
With coupling between nearest neighbors only and $h_z = 0$, the chain maps to free fermions~\cite{Pfeuty1970}, which gives the correlations exactly.

The quasiparticles created by the quench travel at most one site in a time $t = 2$, and
two atoms at distance $d$ become correlated when quasiparticles emitted from the same
point reach both of them, at $t = d$~\cite{Calabrese2006}.
The measured correlations appear along this line.
Behind it they rise to a plateau that decreases with the distance.
The rise of the measured correlations follows the free-fermion one at all six distances; the measured plateaus are lower at the shortest distances and higher at $d = 5$ and $6$.
The free-fermion solution neglects the couplings beyond nearest neighbors, which are present on the QPU. The discrepancies in the plateaus can be attributed to these couplings and to the noise of the device~\cite{Dalyac2026}.

\begin{figure}[htb]
  \centering
  \includegraphics[width=\textwidth]{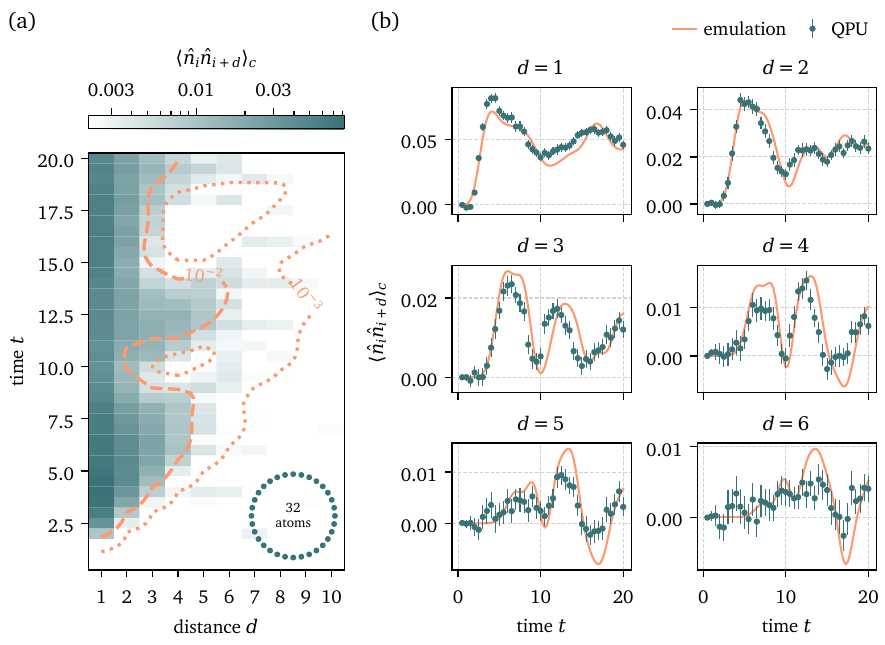}
  \caption{Same as Fig.~\ref{fig:lightcone} with the longitudinal field $h_z = -0.5$.
    The lines in (a) are the contours of the correlations computed with the time-dependent
    variational principle (TDVP) for matrix product states, as implemented in
    emu-mps~\cite{Bidzhiev2025}, on an open line of 48 atoms, at the values written on them.
    The dotted contour follows the weak front discussed in the text.
    The lines in (b) are the correlations of the same computation.
  Each point is obtained from 1000 repetitions with measurement-error mitigation.}
  \label{fig:confinement}
\end{figure}

We now repeat the quench with a longitudinal field, $h_z = -0.5$
(Fig.~\ref{fig:confinement}). The picture changes qualitatively, since most of the
correlations now stay within a few sites and oscillate in time.

To interpret this behavior it is convenient to change the sign of the Hamiltonian. Since
$H$ and the initial state are real, the correlations are the same as those generated by
$-4H$, which describes a ferromagnetic chain. For $h_z < 0$ its longitudinal field favors
the initial state. With coupling between nearest neighbors only, this chain is critical at
$h_x = 1$ and $h_z = 0$, and the longitudinal field opens a gap. We are therefore
quenching from the state favored by the field into a gapped, non-integrable chain. Up to
the weak couplings beyond nearest neighbors, this is close to the quench of
Ref.~\cite{Banuls2011}, where the local observables keep oscillating over long times
instead of relaxing to their thermal values, a regime called weak thermalization. The
energy of the initial state is close to that of the ground state, and the oscillations are
set by the gap of the lowest quasiparticle~\cite{Lin2017}.

In the emulation of Fig.~\ref{fig:confinement} a weak front still propagates, carried by
pairs of these massive quasiparticles, more slowly than for $h_z = 0$. Its amplitude is close to the resolution of the measurement. We note that
$|h_z| = 0.5$ is not weak compared with the coupling. For this reason neither the
integrable field theory of a weak field~\cite{Zamolodchikov1989} nor the picture of mesons
as pairs of domain walls confined by the field, which holds for
$h_x < 1$~\cite{Kormos2017,Liu2019,Mazza2019,Ranabhat2025}, applies quantitatively.

The lines of Fig.~\ref{fig:confinement} are obtained with the matrix-product-state
backend~\cite{Bidzhiev2025} of Section~\ref{sec:backends}, used with its default settings,
which evolves the state with the time-dependent variational principle
(TDVP)~\cite{Haegeman2016,Collura2024}.
Periodic
boundary conditions, as on the ring, are costly for matrix product states. We therefore
emulate an open line of 48 atoms and average the correlations over the pairs of the 24
central atoms, at least 12 sites away from the ends.

The measured points follow the emulated curves at short distances. At intermediate
distances the correlations grow and vanish twice within the measured window, at times
close to those of the emulation, and at the largest distances the signal cannot be
resolved. The remaining differences are not explained by this emulation, which does not include the noise of the device~\cite{Dalyac2026}.

\FloatBarrier 
\section{Conclusion}
\label{sec:conclusion}

We have presented QoolQit, a Python library in which programs for analog neutral-atom
processors are written in dimensionless units and compiled to the physical parameters of
a device.
QoolQit covers the analog mode described by Eq.~\eqref{eq:hamiltonian}: a global drive on
the transition between the ground state and a Rydberg state, with an optional local
detuning, applied to a two-dimensional register.
Graph utilities and embedding algorithms connect this model to problems defined on graphs
and on matrices.

Two applications run on QPUs illustrate this workflow.
In the first one a sweep of the detuning prepares the antiferromagnetic state of a triangular
lattice of 64 atoms.
In the second one a constant drive on a ring of 32 atoms realizes a quench of an Ising chain.
The measured correlations spread along a light cone without longitudinal field, and with a
longitudinal field they stay within a few sites and oscillate in time, as in the
free-fermion and matrix-product-state calculations.
In both applications the program takes a few lines and contains no parameter of the hardware.

A program can be compiled again, unchanged, when the specification of a device changes or a new device becomes available; the compiler checks the limits of Section~\ref{sec:compilation} each time.
The differences that remain between the measurements and the calculations of
Section~\ref{sec:applications} can be studied with the noise models of the devices, which
are available through the same interface.
QoolQit is developed in the open at the repository given in
Section~\ref{sec:architecture}, where contributions and requests are welcome.

\section*{Acknowledgements}
We acknowledge Jo\~ao Moutinho, Thomas Baronnet, Antoine Bussy, Cl\'ement de Terrasson de Montleau, Charles Moussa, Mathieu Garrigues, Vytautas Abramavi\v{c}ius, David Teller, Manu Lahariya and Natalie Pearson for previous collaborations related to the library.

\paragraph{Data and code availability}
The source code of QoolQit is available at \url{https://github.com/pasqal-io/qoolqit}, and the version described in this paper is archived on Zenodo~\cite{qoolqit}.
The scripts that produce the figures and the data measured on the QPUs are available from the authors upon reasonable request.

\paragraph{Funding information}
Pasqal acknowledges funding from the European Union under the project PASQuanS2.1
(HORIZON-CL4-2022-QUANTUM02-SGA, Grant Agreement 101113690).

Claude Opus 5.5 and Claude Fable 5.2 (Anthropic) were used
during the preparation of this manuscript to assist with
copyediting and text polishing, and to assist with portions of the analytical derivations and calculations presented in this work. All AI-assisted derivations
and calculations were independently verified by the authors; all scientific claims, conclusions, and content of this manuscript remain the sole responsibility of the authors.

\bibliography{refs.bib}

\end{document}